\documentclass[aps,prb,reprint,eqsecnum,superscriptaddress,amsmath,amssymb,floatfix]{revtex4-2}

\usepackage{graphicx}
\usepackage[colorlinks=true,linkcolor=blue,citecolor=blue,urlcolor=blue]{hyperref}

\newcommand{\bk}{\mathbf{k}}
\newcommand{\bq}{\mathbf{q}}
\newcommand{\br}{\mathbf{r}}
\newcommand{\bR}{\mathbf{R}}
\newcommand{\TR}{\Theta}

\newcommand{\dz}{\delta\rho_z}
\providecommand{\Tr}{\operatorname{Tr}}
\providecommand{\im}{\operatorname{Im}}

\usepackage{bm}

\begin{document}
\lefthyphenmin=2\relax \righthyphenmin=3\relax

\title{Revealing hidden superconducting symmetry with spin-polarised quasiparticle interference}

\author{M. Bunney}
\author{L. C. Rhodes}
\affiliation{School of Physics and Astronomy, University of St Andrews, North Haugh, St Andrews, KY16 9SS, United Kingdom}
\author{S. Rachel}
\affiliation{School of Physics, University of Melbourne, Parkville, VIC 3010, Australia}
\author{H. D. Scammell}
\affiliation{School of Mathematical and Physical Sciences, University of Technology Sydney,\\ Ultimo, NSW 2007, Australia}

\begin{abstract}
Superconducting pairing can occur in a spatially non-trivial
representation of the crystal point group and yet leave no
trace of broken spatial symmetry in conventional scanning
tunnelling microscopy. Of particular interest are chiral
superconductors, such as $p+ip$ and $d+id$, for which
reflection in a plane containing the chiral axis reverses
the chirality but leaves the local density of states
unchanged. We classify such hidden superconducting orders
according to which spatial symmetries require time reversal
to restore the order parameter up to a gauge phase.
We show that, in the presence of spin--orbit coupling,
the spatial symmetry of spin-polarised quasiparticle
interference (spin QPI) around a non-magnetic impurity reveals precisely this information.
Using minimal models, we illustrate how to identify the
symmetry class even for an unknown tip orientation,
provided an out-of-plane contribution can be resolved.
We then apply our protocol to realistic models of
Sn/Si(111) and Sr$_2$RuO$_4$, demonstrating how spin
QPI distinguishes between competing proposals for
the superconducting pairing symmetry in each material.
We further show how the onset of spin QPI on cooling
can distinguish a direct transition into a chiral state
from successive transitions involving distinct pairing
representations.
\end{abstract}

\maketitle

\section{Introduction}

Scanning tunnelling microscopy (STM) has proven to be a
powerful tool for identifying the symmetry of electronic
order, as illustrated by sublattice-resolved imaging in
cuprates~\cite{Fujita2014} and studies of broken symmetry
in twisted graphene~\cite{Hong2022,Nuckolls2023}.
More generally, a group-theoretical decomposition of the
local density of states (LDOS) provides a means of
identifying the symmetry of the underlying electronic
order parameter~\cite{Ingham}.

Superconductivity, however, presents an interesting
challenge to this approach.
Consider, for instance, the two $p$-wave pairing
components $p_x$ and $p_y$. Either component, taken
alone, singles out a direction in the crystal.
What then becomes of this direction when the two
condense in the combination $p_x+ip_y$?
A rotation simply changes the overall phase of the
superconducting order parameter, which drops out of
any gauge-invariant observable. A vertical mirror, say
$y\mapsto-y$, on the other hand, takes $p_x+ip_y$ to $p_x-ip_y$.

These are distinct superconducting states, but as
they are related by time reversal (TR), conventional
STM measures precisely the same charge LDOS in either
state. Thus, despite pairing in a spatially non-trivial
representation of the crystal point group, the LDOS
retains the full spatial symmetry of the normal state.
We refer to such states as \textit{hidden
superconducting orders}.

Of particular interest are chiral superconductors,
such as $p+ip$ and $d+id$, which arise from complex
combinations of two symmetry-related pairing
components. Such states can support topologically
non-trivial Bogoliubov quasiparticle bands and
protected edge modes~\cite{ReadGreen,BlackSchaffer2014,
KallinBerlinsky}.
A longstanding challenge has been to establish whether
a given candidate superconductor is indeed chiral.
One difficulty is that even an unambiguous observation
of broken TR does not establish chiral pairing.
Two symmetry-unrelated pairing components can also
condense with a complex relative phase, breaking TR
while remaining equally well concealed from
conventional STM.

To distinguish these hidden superconducting orders we
ask two questions. First, which spatial symmetries
require TR to restore the superconducting state? Second,
are the two pairing components related by symmetry, as
in a chiral superconductor, or do they belong to distinct
representations?
Our approach is to combine two ingredients:
impurity scattering, which couples the superconducting
order parameter at distinct momenta, and spin-polarised
STM, which provides access to a TR-odd observable.
Interestingly, impurity scattering can also give rise to a
finite polar Kerr effect in a chiral superconductor~\cite{Goryo2008,Lutchyn2009}.

Throughout this work we refer to the impurity-induced
LDOS, in either real or momentum space, as
quasiparticle interference (QPI).
QPI has long been used to infer the momentum dependence
of superconducting gaps~\cite{Hoffman2002,McElroy2003,Rhodes_QPIreview_2026}
and their relative signs~\cite{Hanaguri2009,Hirschfeld2015}.
Here we show how spin-polarised QPI can reveal and
distinguish all symmetry classes of hidden superconducting
order, and provide a direct route to identifying
chiral superconductivity.

To this end, building on the symmetry classification of
superconducting states by Volovik and
Gor'kov~\cite{VolovikGorkov1985}, we first establish
a general classification of hidden superconducting
orders.
Remarkably, in the presence of spin--orbit coupling
(SOC), the symmetry class of the superconducting
order can be read off directly from the spatial
symmetry of spin QPI around a fully symmetric,
non-magnetic impurity, without recourse to
microscopic modelling of the gap.
This is possible even without prior knowledge of the tip
polarisation direction, provided a finite out-of-plane
spin contribution can be resolved.
Of particular interest is the symmetry class containing
the much-sought-after chiral superconductors, such as
$p+ip$ and $d+id$.
We further show how following the spin QPI through the
superconducting transition allows us to distinguish
chiral pairing arising from two symmetry-related
components from complex combinations of distinct
pairing representations, such as the $d+ig$ state
proposed in Refs.~\cite{kivelson2020,yuan2023} and discussed
in Sec.~\ref{sec:sr}.

\section{Hidden superconducting orders}

Let us first formalise what we mean by a hidden
superconducting order. We consider TR-breaking
superconducting states for which every operation
$g$ -- i.e. spatial rotations and mirrors --
of the relevant normal-state point group $G$
can be restored by a gauge transformation, possibly
in combination with TR. For QPI, the relevant group
$G$ is the symmetry group of the impurity site.

To classify these orders we ask a simple question.
For each spatial symmetry operation $g$, is TR
required to restore the superconducting state?
For simplicity, suppose that the momentum dependence of
the gap is described by a single complex function
$\Delta(\bk)$ of definite parity. For instance, for a
single-orbital singlet this is the coefficient of
$i\sigma_y$ in the gap matrix. For such a scalar gap we write
\begin{equation}
\varepsilon(g)=
\begin{cases}
+1,&\Delta(g\bk)=e^{i\varphi_g}\Delta(\bk),\\
-1,&\Delta(g\bk)=e^{i\varphi_g}\Delta^*(\bk).
\end{cases}
\label{eq:eps}
\end{equation}
Two operations which each require TR combine to
give one which does not. Thus
$\varepsilon(g_1g_2)=\varepsilon(g_1)\varepsilon(g_2)$,
i.e. these signs form a real one-dimensional
irreducible representation (irrep) of $G$.
We denote the irrep by $\varepsilon$ and its sign under
a particular operation $g$ by $\varepsilon(g)$.
We give the general classification, including the
spinful case, and its relation to the superconducting
classes of Volovik and Gor'kov~\cite{VolovikGorkov1985},
in Sec.~\ref{sec:hidden} of the Supplementary
Material (SM).

\begin{table}[b]
\centering
\caption{Characters of the allowed hidden superconducting
orders $\varepsilon$ in $C_{6v}$ and the corresponding
spatial symmetries of spin QPI around a fully symmetric,
non-magnetic impurity. $E$ is the identity, $C_n$ are rotations and $\sigma_{v/d}$ are mirrors.}
\label{tab:classification}
\begin{tabular*}{\columnwidth}
{@{\extracolsep{\fill}}ccccccc|cc@{}}
\hline\hline
$\varepsilon$ & $E$ & $2C_6$ & $2C_3$ & $C_2$
& $3\sigma_v$ & $3\sigma_d$
& $\delta\rho_z$ & $(\delta\rho_x,\delta\rho_y)$\\
\hline
$A_1$ & $+$ & $+$ & $+$ & $+$ & $+$ & $+$ & $A_2$ & $E_1$\\
$A_2$ & $+$ & $+$ & $+$ & $+$ & $-$ & $-$ & $A_1$ & $E_1$\\
$B_1$ & $+$ & $-$ & $+$ & $-$ & $+$ & $-$ & $B_2$ & $E_2$\\
$B_2$ & $+$ & $-$ & $+$ & $-$ & $-$ & $+$ & $B_1$ & $E_2$\\
\hline\hline
\end{tabular*}
\end{table}

Taking $G=C_{6v}$ as our working example, the allowed
irreps $\varepsilon$ are listed in
Table~\ref{tab:classification}.
Consider first the familiar example of $p+ip$ pairing,
with $\Delta(\bk)\propto k_x+ik_y$.
Under a sixfold rotation $C_6$ and a mirror reflection
$m:(k_x,k_y)\mapsto(k_x,-k_y)$, we have
\begin{align}
    \Delta(C_6\bk)&=e^{i\pi/3}\Delta(\bk),\nonumber\\
    \Delta(m\bk)&=\Delta^*(\bk).
\end{align}
Thus, rotations require only a gauge transformation,
whereas mirrors additionally require TR.
Reading off the corresponding characters from
Table~\ref{tab:classification}, we identify
$\varepsilon=A_2$.
The same holds for $d+id$ pairing, with the only
difference being that the phase acquired under $C_6$
is now $e^{2i\pi/3}$.

Perhaps less obviously, consider the combination
$A_1+iA_2$. Both pairing components are invariant
under rotations, whereas only the $A_2$ component
changes sign under reflection. Hence
\begin{align}
    \Delta(C_6\bk)&=\Delta(\bk),\nonumber\\
    \Delta(m\bk)&=\Delta^*(\bk),
\end{align}
and we again identify $\varepsilon=A_2$.
An identical classification follows for $B_1+iB_2$,
since both components change sign under $C_6$,
amounting to a global gauge phase of $\pi$,
while having opposite mirror parities.

\begin{figure*}[t]
\centering
\includegraphics[width=\linewidth]{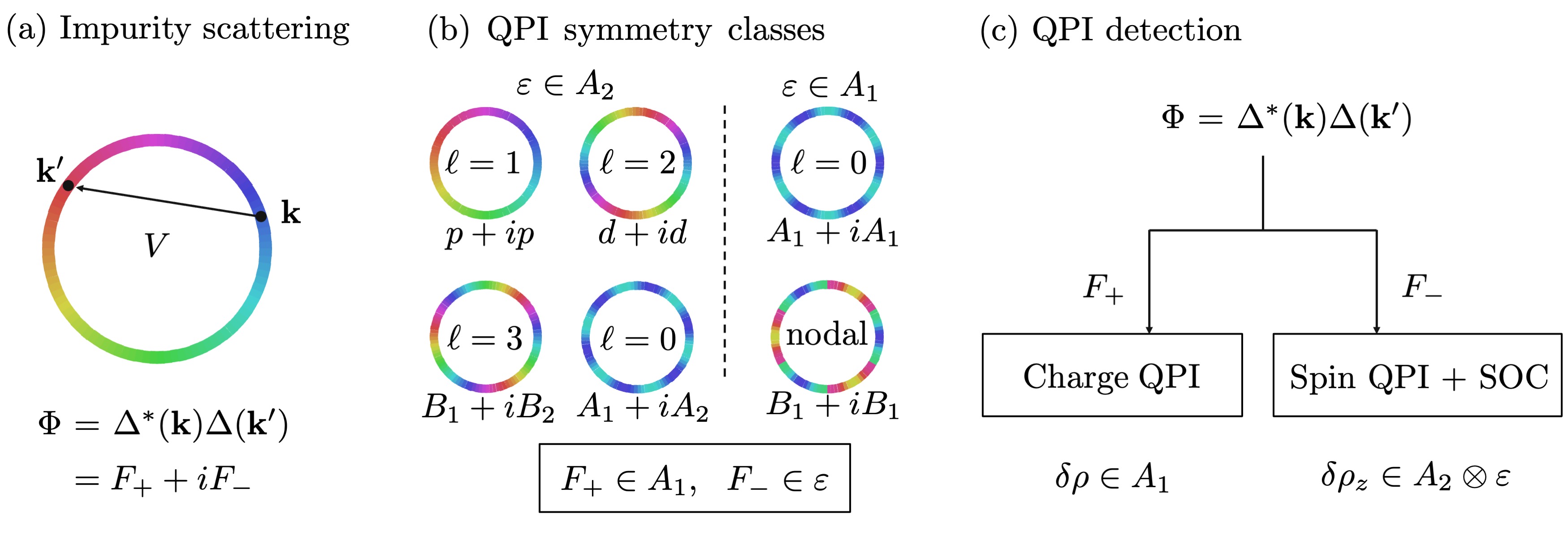}\par
\caption{Symmetry-based detection of complex superconducting
order.
(a) Impurity scattering couples the gap at distinct
momenta, giving rise to the gauge-invariant bilinear
$\Phi=F_++iF_-$.
(b) Colour shows the orbital gap phase on a circular
Fermi surface.
The $\varepsilon=A_2$ examples are $e^{i\theta}$, $e^{2i\theta}$,
$e^{3i\theta}$ and $1+ia\sin6\theta$, with phase
windings $\ell=1,2,3,0$, respectively.
The $\varepsilon=A_1$ examples are $1+ia\cos6\theta$ and
$\cos3\theta+ia\cos9\theta$ ($a>0$); the latter is
nodal and has no well-defined winding on the circle.
For the two $\ell=0$ gaps, the phase on the $\theta=0$ mirror
is zero for $A_1+iA_2$ and maximal for $A_1+iA_1$.
Odd orbital harmonics require a compatible spin or
orbital pairing matrix.
The cases $\varepsilon=B_1,B_2$ are not shown.
In each case $F_+\in A_1$ and $F_-\in\varepsilon$.
(c) For a fully symmetric, non-magnetic impurity,
charge QPI transforms as $A_1$ for both classes,
whereas spin QPI measured with an arbitrarily
polarised tip has symmetry-allowed contributions in
$A_1\oplus E_1$ and $A_2\oplus E_1$, respectively.
Spin--orbit coupling (SOC) provides the coupling
between spin and momentum in the singlet model.
}\label{fig:principle}
\end{figure*}

Suppose instead that two independent harmonics of
$A_1$ condense with a complex relative phase, as in
multiband $s+is$ pairing~\cite{Maiti2015,Boker2017}.
TR is again broken, but now the entire superconducting
order parameter is invariant under both rotations
and reflections. Consequently, no spatial operation
requires TR, i.e. $\varepsilon=A_1$. Example pairing functions belonging to classes $\varepsilon=A_1$ and $A_2$ are shown in Fig.~\ref{fig:principle}(b). 
More generally, even a rotation can require TR.
On a square lattice, for instance, a $90^\circ$
rotation takes $s+id_{x^2-y^2}$ to $s-id_{x^2-y^2}$,
giving $\varepsilon=B_1$ in $C_{4v}$.
This classification also corresponds to taking the product of the two irreps comprising the complex pairing, i.e. for $\Gamma_1 \pm i \Gamma_2$ pairing, $\varepsilon=\Gamma_1\otimes \Gamma_2$. This form provides a clue for detecting the hidden orders. 

How does this classification enter QPI?
The central quantity in our analysis is the
gauge-invariant bilinear
\begin{align}
    \Phi(\bk,\bq)
    &=\Delta^*(\bk)\Delta(\bk+\bq)\nonumber\\
    &=F_+(\bk,\bq)+iF_-(\bk,\bq),
\end{align}
with $F_\pm\in\mathbb{R}$. Here $\bk$ and $\bk+\bq$ are the
momenta of a quasiparticle before and after it scatters off
the impurity.
At equal momenta, this bilinear reduces to
$|\Delta(\bk)|^2$, and its imaginary component
vanishes. Impurity scattering, however, provides
access to the relative phase of the superconducting
gap at distinct momenta, as illustrated in
Fig.~\ref{fig:principle}(a).

The significance of this bilinear becomes apparent
upon applying Eq.~\eqref{eq:eps}. The two gauge
phases cancel, leaving either $\Phi$ or $\Phi^*$
according to whether $g$ requires TR. Hence
\begin{align}
 F_+(g\bk,g\bq)&=F_+(\bk,\bq),\nonumber\\
 F_-(g\bk,g\bq)&=\varepsilon(g)F_-(\bk,\bq).
 \label{eq:bilinear}
\end{align}
The real part is even under TR and fully symmetric
under the point group ($F_+\in A_1$). Remarkably, the
imaginary part is odd under TR and transforms under
precisely the irrep labelling the hidden order
($F_-\in\varepsilon$). It thus carries the very information
lost in a spatial symmetry analysis of the charge LDOS.

Below we show how to extract this information from
the spatial symmetry of spin QPI.

\section{Symmetry of spin QPI}
To see how the relative phase enters QPI, write the gap as $\Delta(\bk)=\eta_1 f_1(\bk)+\eta_2 f_2(\bk)$, with $f_i(\bk)$ the real form factors (i.e. basis functions of the irreps) of common parity in a TR-adapted basis. Its relative phase enters $F_-$ through $\kappa=\im(\eta_1^*\eta_2)$, multiplied by the wedge product of the two form factors,
\begin{equation}
F_-=\kappa(f_1(\bm k) f_2(\bm k+\bm q)-f_2(\bm k) f_1(\bm k+\bm q)).\label{eq:wedge}
\end{equation}
TR conjugates the amplitudes and reverses $\kappa$. Reversing both momenta in the same state, however, leaves the wedge product unchanged. We can establish the TR properties of the measured LDOS directly, without assuming a particular form for the gap.

Let $H[\Delta]$ be the Bogoliubov--de Gennes (BdG) Hamiltonian for a
gap $\Delta$, including any gap texture induced by the defect.
Assume that the normal state and the defect preserve time reversal (TR),
that the probe is passive, and that no external TR-odd field is present.
If $\Delta_{\rm TR}$ is the time-reversed partner of $\Delta$, then
$H[\Delta_{\rm TR}]=\Theta H[\Delta]\Theta^{-1}$ up to a global gauge
transformation, where $\Theta$ denotes the antiunitary TR operator.

Write a BdG eigenstate of energy $E_n(\Delta)$ in terms of
its electron and hole spinors $u_n(\br;\Delta)$ and
$v_n(\br;\Delta)$, respectively. On a lattice the normalisation
is $\sum_{\br} (u_n^\dagger u_n+v_n^\dagger v_n)=1$.
Summing over both signs of the BdG spectrum, we obtain
the charge ($a=0$, $\sigma_0=1$) and spin ($a=x,y,z$) LDOS
\begin{equation}
 \rho_a(\br,\omega;\Delta)=\sum_n u_n^\dagger(\br;\Delta)\sigma_a u_n(\br;\Delta)
 \delta[\omega-E_n(\Delta)] .
\end{equation}
The time-reversed partner has the same energy and, in the physical spin basis, electron spinor $i\sigma_y u_n^*$. It therefore contributes the same local charge weight and the opposite spin weight. Summing over states gives, at each position and energy, with $\rho=\rho_0$ and $\boldsymbol\rho_s=(\rho_x,\rho_y,\rho_z)$,
\begin{align}
 \rho(\Delta_{\rm TR})&=\rho(\Delta),\label{eq:charge}\\
 \boldsymbol\rho_s(\Delta_{\rm TR})&=-\boldsymbol\rho_s(\Delta).\label{eq:spin}
\end{align}
Since these identities also hold in the clean system, subtracting its LDOS for the same superconducting state gives charge QPI $\delta\rho=\rho-\rho^{(0)}$ and spin QPI $\delta\boldsymbol\rho_s=\boldsymbol\rho_s-\boldsymbol\rho_s^{(0)}$ with the same TR parities, at any defect strength and in real or momentum space.

In spin-polarised STM, opposite tip polarisations give differential conductances $\mathcal G_\pm=a_0\rho\pm a_s\mathbf n\cdot\boldsymbol\rho_s$ at matched tunnelling conditions~\cite{Wiesendanger}. Here $\mathbf n$ sets the polarisation direction. After subtracting the clean background, their difference measures $2a_s\delta\rho_{\mathbf n}$, where $\delta\rho_{\mathbf n}=\mathbf n\cdot\delta\boldsymbol\rho_s$. A finite signal in even one tip direction therefore establishes broken TR under the assumptions above.

\begin{figure*}[t]
\centering
\resizebox{.85\linewidth}{!}{%
\includegraphics{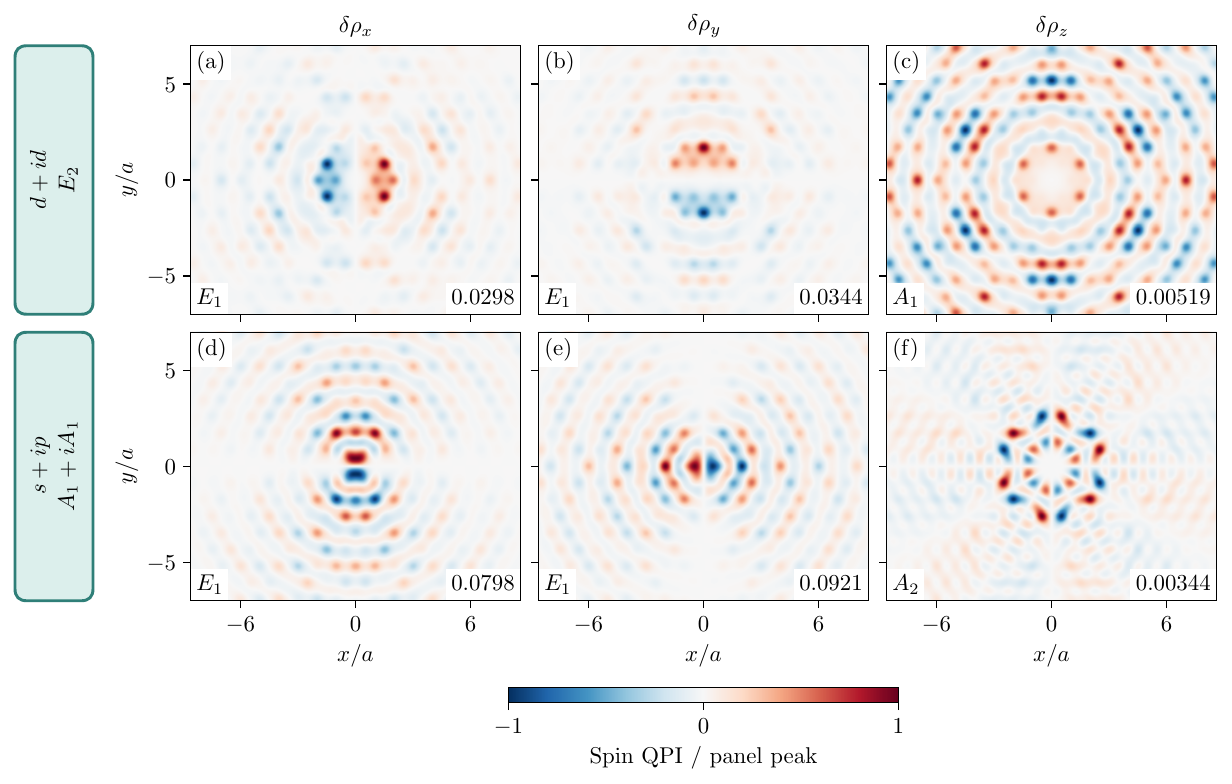}}
\caption{
    Spin QPI centred on a scalar impurity in a minimal triangular lattice model.
    The model contains Rashba spin--orbit coupling, which creates an in-plane spin texture.
    Upper and lower rows show spin QPI responses for $d+id$ ($E_2$) and $s+ip$ ($A_1 + i A_1$) superconducting pairings. The $p$-wave pairing is helical $p_y d_x - p_x d_y$.
    By the selection rules (Eq.\,\eqref{eq:selection}), $\delta \rho_z \in \varepsilon \otimes A_2$, which means that the superconducting classes are $A_2$ and $A_1$ for the $d+id$ and $s+ip$ pairings.
    Spin QPI is calculated as the change in the continuum local density of states in the Born approximation, using $s$-wave orbitals centred on lattice sites as the Wannier orbitals.
    The irrep of $C_{6v}$ that the spin QPI transforms under is listed in the bottom left of each panel.
    Each panel is normalised to its own maxima; the absolute values of the peaks are shown in the bottom right of each panel.
}
\label{fig:compare}
\end{figure*}

How can $\varepsilon$ be read off from QPI? Consider a non-magnetic
impurity with site symmetry $G$, here $G=C_{6v}$; for an impurity on a
high-symmetry site this coincides with the point group of the surface.
Magnetic impurities are discussed in Sec.~\ref{sec:magnetic} of the SM. Under a
spatial operation $g$ the spin transforms as an axial vector, and
whenever $g$ must be combined with TR to restore the superconducting
state, Eq.~\eqref{eq:spin} supplies the additional sign
$\varepsilon(g)$. Combining the two gives the selection rules
summarised in Table~\ref{tab:classification} and Fig.~\ref{fig:principle}(c),
\begin{equation}
 \delta\rho\in A_1,\qquad
 (\delta\rho_x,\delta\rho_y)\in E_1\otimes\varepsilon,\qquad
 \dz\in A_2\otimes\varepsilon .
 \label{eq:selection}
\end{equation}
Charge QPI retains the full site symmetry irrespective of $\varepsilon$. Inverting the last relation gives our key result that $\varepsilon=A_2\otimes\Gamma_{z}$, where $\Gamma_{z}$ is the spatial irrep of the $\dz$ map: a fully symmetric $\dz$ map identifies $\varepsilon=A_2$, a mirror-odd one $\varepsilon=A_1$, and $\dz$ maps in $B_2$ or $B_1$ identify $\varepsilon=B_1$ or $B_2$ (Table~\ref{tab:classification}). Figure~\ref{fig:compare} shows the two cases $\varepsilon=A_2$ and $\varepsilon=A_1$. The $\dz$ map gives $\varepsilon$ most directly, but if the tip polarisation is known, a purely in-plane map also suffices: the in-plane components transform differently under mirrors in the two cases, e.g.\ $\delta\rho_x$ is odd under $x\mapsto-x$ for $\varepsilon=A_2$ and even for $\varepsilon=A_1$. For $\varepsilon=B_1,B_2$ the in-plane maps lie instead in $E_2$. A related idea uses the static magnetisation around a defect to distinguish $s+is$ from $s+id$~\cite{LinMaitiChubukov}.
Details about the minimal model, the QPI simulation and additional superconducting classes are given in Sec.\,\ref{sec:model} of the SM.

How does the gap bilinear enter this observable? For a defect
vertex $V$, the correction to the Green's function is
$\delta G=G_0TG_0$, with $T=(1-VG_0)^{-1}V$. The retarded, electron
block of $G$, here denoted $G^R_{ee}$, gives the spin QPI,
\begin{equation}
\delta\boldsymbol\rho_s(\br,\omega)=-\pi^{-1}\im\Tr\!\left[
 \boldsymbol\sigma\,\delta G^R_{ee}(\br,\br;\omega)\right].
 \label{eq:measured}
\end{equation}
For illustration, consider a spin-singlet superconductor
with a scalar impurity potential $v_{\bq}$. In the Born
approximation (full $T$-matrix is dealt with in the Sec.\,\ref{sec:generalisation} of the SM), scattering between momenta $\bk$ and
$\bk'=\bk+\bq$ gives
$\delta G(\bk,\bk')=G_0(\bk)v_{\bq}\tau_z G_0(\bk')$, where $\tau_z$ acts in Nambu space.
The product of anomalous Green's functions then introduces
precisely the gap bilinear discussed above,
$\Delta^*_{\bk}\Delta_{\bk'}=F_++iF_-$. 

In the absence of SOC, spin-rotation symmetry precludes
any spin response for a spin-singlet superconductor,
even when the superconducting state breaks TR.
SOC, whether atomic ($\mathbf{L}\cdot\mathbf{S}$) or arising
from broken inversion symmetry (e.g.\ Rashba), removes this
independent spin rotation, so that spin transforms as an axial
vector of the point group~\cite{winkler2003} and each component
allowed by Eq.~\eqref{eq:selection} is generically finite.

For concreteness, we consider the antisymmetric SOC
allowed at a surface,
\begin{equation}
    H_{\rm SOC}(\bk)
    =\alpha\,\mathbf g_{\bk}\cdot\boldsymbol\sigma,
\end{equation}
where $\alpha$ is the SOC strength and $\mathbf g_{\bk}$
is odd in momentum. For the two-dimensional $C_{6v}$
system considered here, $C_{2z}$ symmetry further
constrains $\mathbf g_{\bk}$ to lie entirely in
plane~\cite{samokhin2009}.

Expanding the two Green's functions in powers of $\alpha$, we encounter spin
traces of the form
\begin{align}
 \Tr[\sigma_a(\mathbf g_{\bk}\cdot\boldsymbol\sigma)]
 &=2g_{\bk,a}, \quad a=x,y,\\
 \Tr[\sigma_z(\mathbf g_{\bk}\cdot\boldsymbol\sigma)
             (\mathbf g_{\bk'}\cdot\boldsymbol\sigma)]
 &=2i(\mathbf g_{\bk}\times\mathbf g_{\bk'})_z.
 \label{eq:bornspin}
\end{align}
Thus, an in-plane spin response is allowed already at
first order in SOC. Perhaps more surprisingly, despite
the Rashba spin texture lying entirely in plane, scattering
between non-collinear spin textures allows for an
out-of-plane response at second order in SOC.
We therefore expect the in-plane signal to be generically stronger
for weak SOC;
the numerical QPI results of Fig.~\ref{fig:compare} are consistent with this.

Finally, under the change of variables
$(\bk,\bk')\rightarrow(-\bk',-\bk)$, which leaves $\bq$
unchanged, both the combined spin-dependent factors and
$F_-$ change sign. Their product can therefore survive the
momentum sum, whereas the contributions from $F_+$ and the
normal Green's functions cancel (SM). For charge QPI the
opposite occurs, and it is precisely the TR-odd information
contained in $F_-$ that is lost.

\section{Distinguishing hidden orders}
\subsection{What if the tip polarisation is unknown?}
Suppose we measure the upper row of Fig.~\ref{fig:compare}
with a tilted tip. We now see just one image, a superposition
of all three maps. How do we recover the rightmost one?

Compare two points on opposite sides of the impurity.
For $d+id$ the in-plane contributions change sign under
a half turn, whereas the out-of-plane contribution is
unchanged. Simply averaging the two points therefore
gives the desired map, up to an overall factor $n_z$.
More generally, a half turn may itself require TR, in
which case we take the difference instead. Explicitly,

\begin{equation}
 \tfrac12\big[\delta\rho_{\mathbf n}(\br)
 +\varepsilon(C_{2z})\,\delta\rho_{\mathbf n}(-\br)\big]
 =n_z\dz(\br).
 \label{eq:average}
\end{equation}
Of course, we do not know $\varepsilon$ to begin with.
We can simply form both combinations. On the hexagonal
lattice the one-dimensional part of either map comes
entirely from $\dz$, since the in-plane spin contributes
only to $E_1$ or $E_2$ (Table~\ref{tab:classification}).
Projecting onto the one-dimensional irreps~\cite{Ingham}
thus identifies $\varepsilon$ whenever $n_z\dz$ is
resolvable 

\subsection{Distinguishing pairing within class \texorpdfstring{$\varepsilon=A_2$}{A2}}
\begin{figure}[t]
\includegraphics[width=\columnwidth]{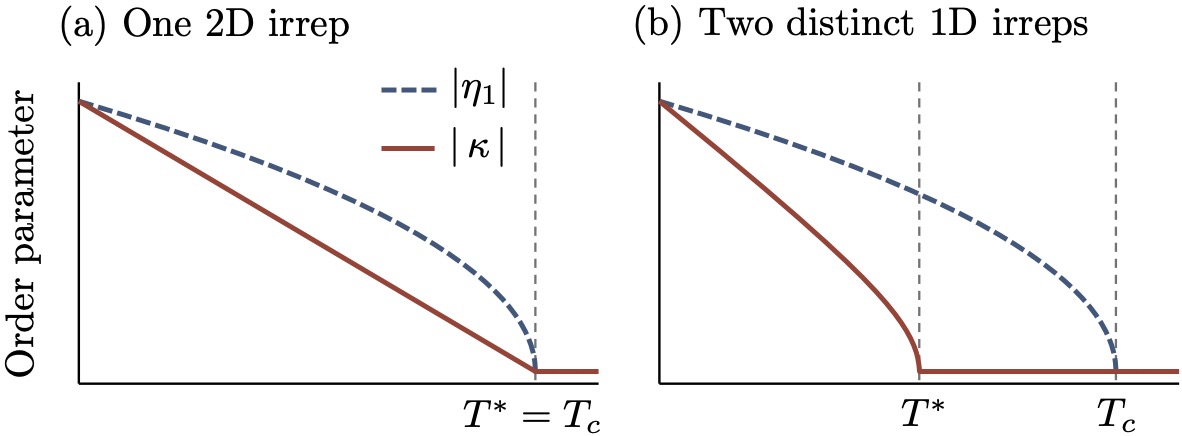}
\caption{Schematic mean-field onsets for (a) a chiral doublet and (b) two distinct one-dimensional irreps. The dashed curve shows the first superconducting amplitude and the solid curve the TR-odd bilinear $|\kappa|=|\im(\eta_1^*\eta_2)|$, each scaled separately. Between $T^*$ and $T_c$ in (b) the sample is superconducting but its spin QPI vanishes. The projected spin signal tracks the bilinear near onset when its response coefficient is regular and nonzero.}\label{fig:onsets}
\end{figure}

Suppose we find a fully symmetric $\dz$ map.
Have we established chiral $d$-wave pairing? Recall
that $A_1+iA_2$ and $B_1+iB_2$ give precisely the same
symmetry. What distinguishes $d+id$ on the hexagonal
lattice is that symmetry relates its two components.
If the transition is directly into the chiral state,
both appear at $T_c$~\cite{Sigrist1991}. For two distinct
irreps, why should the two transition temperatures coincide?
Generically, on cooling through two continuous transitions,
there is an interval in which the sample is superconducting
but preserves TR. Spin QPI first appears at the lower
transition $T^*$ (Fig.~\ref{fig:onsets}).
A split onset rules out a direct chiral transition. Conversely,
coincident onsets can also arise from an accidental
degeneracy. 

Even a signal appearing precisely at $T_c$ need not
originate in the pairing itself. One must exclude a
coexisting magnetic order and field-induced effects.
Measurements above $T_c$ and in zero applied field
provide useful checks, although the former cannot exclude
magnetism setting in together with superconductivity.

\begin{figure}[t]
\centering
\includegraphics[width=\linewidth]{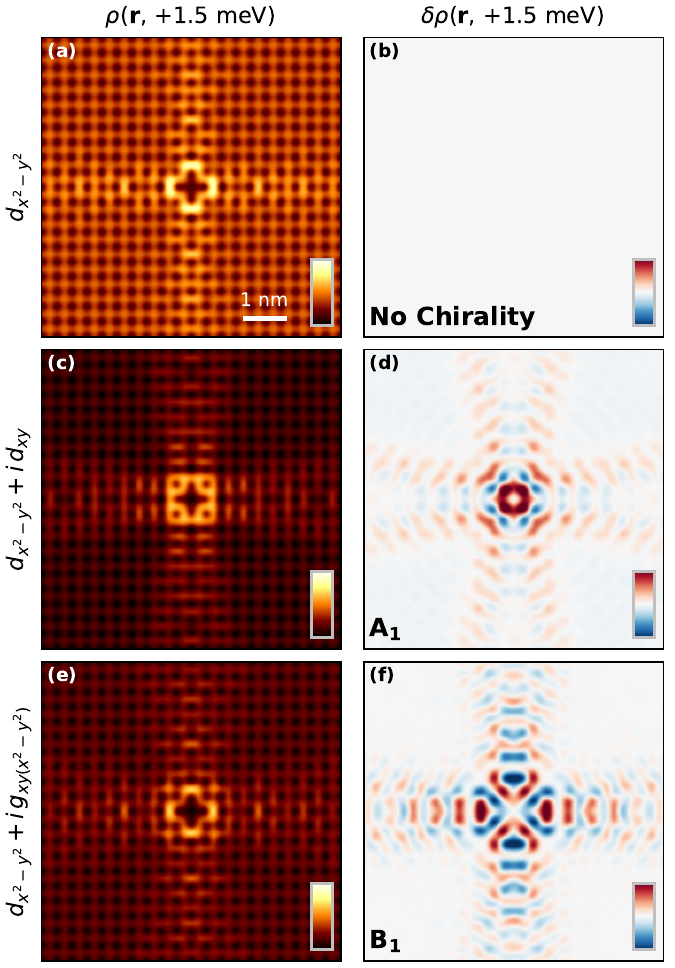}
\caption{\textbf{Differentiating chiral superconductivity in Sr$_2$RuO$_4$}. a) Continuum local density of states image of a defect within a DFT-derived model of Sr$_2$RuO$_4$ that has a conventional d-wave ($B_{1g}$) order parameter put in by hand. b) The difference of the spin up and spin down projections of the cLDOS, which for the pure $B_{1g}$ case is zero. (c,d) the same as (a,b) but with a chiral $d_{x^2-y^2} + id_{xy}$ ($B_{1g} + iB_{2g}$) order parameter. The difference between the spin up and spin down projections now has an $A_1$ symmetry. e,f) The same as (c,d) except with a $d_{x^2-y^2} + ig_{xy(x^2-y^2)}$ ($B_{1g} + iA_{2g}$) order parameter, where the difference between the spin up and spin down projections now has a $B_1$ symmetry, being antisymmetric under a 90 degree rotation.
The cLDOS images are normalised to their maximum.  
}\label{fig:sr}
\end{figure}

\section{Material realisations}\label{sec:materials}
\subsection{Sn/Si(111)}

The triangular lattice of Sn adatoms on Si(111) has
recently emerged as a candidate chiral superconductor,
with both $p+ip$ and $d+id$ pairing proposed
theoretically~\cite{Wolf2022,Biderang2022,Bunney},
and experimental evidence favouring the
latter~\cite{Ming2023,PRX}.
Of particular interest to the present work is a
recently proposed diagnostic of chiral superconductivity
using conventional STM~\cite{CaiZhang,PRX}.
The observation of a node in the charge LDOS at an
impurity site at one bias, accompanied by an antinode
at the opposite bias, has been interpreted as a
fingerprint of chiral pairing.

In Sec.~\ref{sec:node} of the SM we apply our
spin-QPI protocol to a realistic model of
Sn/Si(111)~\cite{Marchetti}.
Interestingly, we find that the node--antinode
diagnostic can yield a false positive.
A TR-invariant helical triplet state exhibits
precisely the same node--antinode structure as
the chiral $d+id$ state
[Fig.~\ref{fig:snsi} of the SM].
The two are, however, readily distinguished by
spin QPI. Whereas the helical state gives a
vanishing spin signal, the chiral state produces
a finite, fully symmetric out-of-plane spin response,
as predicted by our symmetry analysis.

\subsection{\texorpdfstring{Sr$_2$RuO$_4$}{Sr2RuO4}}
\label{sec:sr}

Another very interesting material candidate is Sr$_2$RuO$_4$. For years, many considered it to belong to the spin triplet $E_u$ order parameter, due to misinterpreted Knight shift and muSR measurements \cite{ishida_spin-triplet_1998,ishida_reduction_2020,pustogow_constraints_2019,Li2026}. However, the discussion has now shifted towards singlet order parameters, both non-chiral orders such as pure $d$-wave \cite{Profe_Competition_2024,Profe_Magic_2024}, as well as chiral order parameters, such as $d+id$ and $d+ig$ ~\cite{kivelson2020,yuan2023,Willa_2021_Inhomogeneous,Romer_knight_2019,Romer_superconducting_2021}. Spin-resolved QPI offers a means to differentiate between these cases. 

To show how this can be achieved, in Fig. \ref{fig:sr}(a) we show the result of continuum local density of states (cLDOS) calculation for a DFT-derived model of Sr$_2$RuO$_4$, obtained using calcQPI \cite{calcQPI} with a conventional $d$-wave superconducting order parameter. If we project the spin-up and spin-down density of states (Fig. \ref{fig:sr}(b)) from this calculation and take the difference, the difference is precisely zero because time-reversal symmetry is preserved. However, if we now consider the $d_{x^2-y^2}+id_{xy}$ \cite{Willa_2021_Inhomogeneous} (Fig. \ref{fig:sr}(c,d)) or $d_{x^2-y^2}+ig_{xy(x^2-y^2)}$ \cite{kivelson2020,yuan2023} (Fig. \ref{fig:sr}(e,f)) order parameters a clear difference between the spin-up and spin-down projected QPI images emerge, with the $d+id$ order parameter exhibiting an $A_1$ symmetry in $\delta \rho_z(\mathbf{r},E) = \rho_\uparrow(\mathbf{r},E) -\rho_\downarrow(\mathbf{r},E)$, i.e. symmetric under a 90 degree rotation, whereas the $d+ig$ calculations has $B_1$ symmetry in $\delta \rho_z(\mathbf{r},E)$. This can be easily seen from the fact that under a quarter turn $d_{x^2-y^2}$ changes sign whereas $g_{xy(x^2-y^2)}$ does not. Rather strikingly, the charge image repeats itself after a $90^\circ$ rotation while the spin-$z$ image
reverses sign.

Although there are experimental challenges with resolving the superconducting gap of Sr$_2$RuO$_4$ using QPI from STM measurements, most notably because the superconducting gap is suppressed due to the surface reconstruction\,\cite{marques_magneticfield_2021,sharma_momentum-resolved_2020,Profe_Magic_2024,bhattacharyya_superconducting_2023,SrSurface}, if superconductivity can be measured around a defect on a reconstruction-free surface, this would provide smoking-gun evidence for or against chiral superconductivity in Sr$_2$RuO$_4$.




\section{Conclusion}
Superconductivity presents a peculiar challenge to
symmetry-based probes of electronic order. Owing to
gauge redundancy, even pairing in spatially non-trivial
representations can leave the full spatial symmetry of
the charge LDOS intact. We have classified the
superconducting orders hidden in this way, which
include the much-sought-after chiral superconductors.
Our central result is that their symmetry class,
$\varepsilon$, can be read off directly from the
spatial symmetry of spin QPI, without recourse to
microscopic modelling of the gap. Moreover, by
combining spatial symmetry with the temperature
dependence of spin QPI, we provide a route to
distinguishing chiral superconductivity (e.g. $p+ip$ and $d+id$) from other
TR-breaking pairing states belonging to the very
same symmetry class.

The symmetry arguments developed here extend naturally
to excitonic condensates possessing a relative $U(1)$
symmetry between the participating electronic sectors,
analogous to the gauge $U(1)$ of superconductivity.
We therefore suggest spin QPI as a diagnostic of hidden
excitonic pairing symmetries. Chiral excitonic
condensation has been proposed in kagome metals
\cite{Scammell2023Chiral,Ingham2025vestigial},
transition metal dichalcogenide heterostructures
\cite{Dong2023,Zeng2026}, and the surface states
of topological insulators \cite{ChiralExciton2019}.

For a bulk superconductor it is the symmetry of the
exposed surface at the defect that enters our analysis.
The same order may therefore have different signatures
on different crystal faces. Further candidates include
the proposed $s+is'$ state in Ba$_{1-x}$K$_x$Fe$_2$As$_2$
for $0.7\lesssim x\lesssim0.85$~\cite{grinenko2020}
and the proposed chiral $E_{1g}$ or $E_{2u}$ states
in UPt$_3$~\cite{Bisset2025}.

\textit{Note added.}---While this manuscript was being completed, Ref.~\cite{paymanQPI} appeared. It uses spin-polarised tunnelling around a single magnetic adatom to image the relative sign of the gap between Fermi pockets, separating the data into charge and spin channels by reversing bias and tip polarisation. Ref.~\cite{paymanQPI} also shows that the spin channels vanish at a non-magnetic defect in a TR-invariant host, so that a finite signal there indicates broken TR when SOC or triplet pairing is present, consistent with Eqs.~\eqref{eq:charge} and \eqref{eq:spin}. For chiral states it determines the chirality from vortex-core spectra under field reversal. The classification of hidden orders by the irrep $\varepsilon$, the symmetry of spin QPI around a non-magnetic defect for each class, the protocol for an unknown tip orientation and the onset criterion distinguishing a chiral doublet from distinct irreps are not addressed there. Spin QPI offers a zero-field alternative to the vortex-core test.

\begin{acknowledgments}
S.R.\ acknowledges support from the Australian Research Council through Grant No.\ DP240100168. M.B.\ and L.C.R.\ acknowledge funding from UKRI through Grant No.\,UKRI3345.
The authors thank L.\ Marchetti for the use of his DFT and Wannier models for Sn/Si(111).
\end{acknowledgments}

\textit{Code availability.}---The code used to produce Figs.~\ref{fig:compare}, \ref{fig:fullmaps} and \ref{fig:snsi} and the input files for calcQPI required to reproduce \ref{fig:sr} will be made available via a St Andrews PURE repository.


%

\clearpage
\onecolumngrid
\setcounter{section}{0}
\setcounter{figure}{0}
\setcounter{table}{0}
\counterwithout*{equation}{section}
\setcounter{equation}{0}
\renewcommand{\thesection}{S\arabic{section}}
\renewcommand{\thefigure}{S\arabic{figure}}
\renewcommand{\thetable}{S\arabic{table}}
\renewcommand{\theequation}{S\arabic{equation}}
\renewcommand{\theHsection}{supp.\arabic{section}}
\renewcommand{\theHfigure}{supp.\arabic{figure}}
\renewcommand{\theHtable}{supp.\arabic{table}}
\renewcommand{\theHequation}{supp.\arabic{equation}}

\begin{center}
  {\large\bfseries Supplementary Material}
\end{center}

\section{Classification of hidden superconducting orders}
\label{sec:hidden}

\subsection{Residual symmetry group}

Following Volovik and Gor'kov~\cite{VolovikGorkov1985},
we consider the symmetry group $\mathcal{G}$ of the
normal state, generated by spatial operations $g\in G$,
global gauge transformations $e^{i\varphi}\in U(1)$
and time reversal $\TR$.

A superconducting state is characterised by its
residual symmetry group,
\begin{equation}
    H_{\Delta}=\{h\in\mathcal{G}\,|\,h\hat\Delta
    =\hat\Delta\},
\end{equation}
i.e. the subgroup of operations which leave the
superconducting order parameter invariant.  We consider translation-invariant
superconducting states and assume that spin and
spatial rotations are coupled by SOC.

Of particular interest to the present work are
TR-breaking superconducting states for which every
spatial operation $g\in G$ remains a symmetry when
combined with an appropriate gauge transformation
and, possibly, TR. We refer to these as \textit{hidden
superconducting orders}, since the charge LDOS
retains the full spatial symmetry $G$.

Importantly, for QPI the relevant group $G$ is the
site symmetry group of the non-magnetic defect.
Accordingly, the pairing representation of the bulk
crystal must first be restricted to this group.

\subsection{Classification by \texorpdfstring{$\varepsilon$}{epsilon}}

Since the LDOS is gauge invariant, we need not keep
track of the gauge transformations entering
$H_\Delta$. We need only specify which spatial
operations require TR. To this end we define
\begin{equation}
\varepsilon(g)=
\begin{cases}
+1,&g\hat\Delta=e^{i\varphi_g}\hat\Delta,\\
-1,&g\hat\Delta=e^{i\varphi_g}\TR\hat\Delta.
\end{cases}
\end{equation}
Here $g$ acts on both momentum and the internal
degrees of freedom of the Cooper pair. For a scalar
gap of definite momentum parity this reduces to
Eq.~\eqref{eq:eps} of the main text.

Since the superconducting state breaks TR, the two
possibilities are mutually exclusive. Furthermore,
two operations which each require TR combine to give
one which does not. It follows that
\begin{equation}
    \varepsilon(g_1g_2)
    =\varepsilon(g_1)\varepsilon(g_2).
\end{equation}
Hence the signs $\varepsilon(g)$ are the characters
of a real one-dimensional irrep of $G$.

This provides a particularly simple classification
of hidden superconducting orders. Irrespective of
the microscopic structure of the gap, the number of
distinct symmetry classes accessible to spin QPI
is bounded by the number of real one-dimensional
irreps of the site group. For both $C_{6v}$ and
$C_{4v}$ there are four such irreps,
$A_1,A_2,B_1,B_2$, whereas for $C_{3v}$ there
are only two, $A_1$ and $A_2$.

For pairing in a complex combination of two real
one-dimensional irreps, $\Gamma_1\pm i\Gamma_2$,
the classification is particularly intuitive.
An operation which changes the sign of both
components amounts to a global gauge transformation,
whereas one which changes the sign of only one
component requires TR. Consequently,
\begin{equation}
    \varepsilon=\Gamma_1\otimes\Gamma_2.
    \label{eq:eps_product}
\end{equation}
This also makes apparent the connection to the gap
bilinear introduced in the main text. The imaginary
part of $\Delta^*(\bk)\Delta(\bk+\bq)$ contains
precisely one factor from each pairing component,
and hence transforms as their product.

For distinct irreps, a relative phase of $\pm\pi/2$
is required for the TR-breaking order to be hidden.
For two independent harmonics of the same
one-dimensional irrep, however, any TR-breaking
relative phase is allowed and
$\varepsilon=\Gamma_1\otimes\Gamma_1=A_1$.

For a chiral combination of the two components of
an $E$ doublet of $C_{nv}$, rotations amount to
global gauge transformations, whereas all vertical
mirrors require TR. Thus $\varepsilon=A_2$,
irrespective of the phase winding of the gap.

\subsection{Examples}

Table~\ref{tab:hidden_examples} summarises the
classification for several pairing states considered
in this work.

\begin{table}[tbp]
\centering
\caption{Classification of representative hidden
superconducting orders and the corresponding spatial
symmetry of out-of-plane spin QPI around a
non-magnetic defect of site symmetry $G$.
We abbreviate $d=d_{x^2-y^2}$, $d'=d_{xy}$ and
$g=g_{xy(x^2-y^2)}$. Superscripts distinguish
independent harmonics of the same irrep.
Odd orbital harmonics require a compatible spin
or orbital pairing matrix.}
\label{tab:hidden_examples}
\begin{ruledtabular}
\begin{tabular}{clccc}
$G$ & Pairing & Pairing irreps
& $\varepsilon$ & $\delta\rho_z$ \\
\hline
$C_{6v}$
& $p_x+ip_y$ & $E_1$ & $A_2$ & $A_1$\\
& $d+id'$ & $E_2$ & $A_2$ & $A_1$\\
& $A_1+iA_2$ & $A_1\oplus A_2$ & $A_2$ & $A_1$\\
& $B_1+iB_2$ & $B_1\oplus B_2$ & $A_2$ & $A_1$\\
& $A_1^{(a)}+iA_1^{(b)}$ & $A_1\oplus A_1$ & $A_1$ & $A_2$\\
& $B_1^{(a)}+iB_1^{(b)}$ & $B_1\oplus B_1$ & $A_1$ & $A_2$\\
\hline
$C_{4v}$
& $p_x+ip_y$ & $E$ & $A_2$ & $A_1$\\
& $d+id'$ & $B_1\oplus B_2$ & $A_2$ & $A_1$\\
& $d+ig$ & $B_1\oplus A_2$ & $B_2$ & $B_1$\\
& $s+id$ & $A_1\oplus B_1$ & $B_1$ & $B_2$\\
& $s+id'$ & $A_1\oplus B_2$ & $B_2$ & $B_1$\\
& $s+is'$ & $A_1\oplus A_1$ & $A_1$ & $A_2$\\
\end{tabular}
\end{ruledtabular}
\end{table}

An important distinction between the hexagonal and
square lattices concerns pairing components having
the same eigenvalue under $C_{2z}$, as is the case
for a two-dimensional scalar gap of definite parity.
For such pairing $\varepsilon(C_{2z})=+1$.
In $C_{6v}$, since $C_{2z}=C_6^3$, we have
\begin{equation}
    \varepsilon(C_{2z})=\varepsilon(C_6)^3=+1,
\end{equation}
which restricts $\varepsilon$ to $A_1$ and $A_2$.
In $C_{4v}$, however,
\begin{equation}
    \varepsilon(C_{2z})=\varepsilon(C_4)^2=+1
\end{equation}
for either sign of $\varepsilon(C_4)$, allowing
all four symmetry classes.

An example of particular relevance to Sr$_2$RuO$_4$
is the proposed $d_{x^2-y^2}+ig_{xy(x^2-y^2)}$
state~\cite{kivelson2020,yuan2023}. Restricting the
bulk pairing irreps $B_{1g}$ and $A_{2g}$ of
$D_{4h}$ to $C_{4v}$ gives
\begin{equation}
    \varepsilon=B_1\otimes A_2=B_2,
\end{equation}
and consequently $\delta\rho_z\in
A_2\otimes B_2=B_1$, as illustrated in Fig.~4
of the main text.

Finally, it is instructive to compare $d+id'$
pairing on the hexagonal and square lattices.
In the former the two pairing components belong
to the same two-dimensional irrep, $E_2$, whereas
in the latter they belong to distinct
one-dimensional irreps, $B_1$ and $B_2$.
Nevertheless, both have $\varepsilon=A_2$ and
hence exhibit a fully symmetric out-of-plane
spin QPI map. Only in the former case, however,
are the two pairing instabilities related by
symmetry, motivating the temperature-dependent
diagnostic discussed in the main text.

\section{Green's function formalism for QPI scattering}

We briefly recall how to calculate QPI for a single impurity~\cite{balatsky2006,Hirschfeld2015}, following Ref.~\cite{Bunney}.

Consider a mean-field superconducting Hamiltonian:
\begin{equation}
    H_0 = \sum_{ \alpha \beta \, \bk} h_{\alpha \beta} (\bk) \,  c^\dagger_{\alpha \bk} c^{\phantom{\dagger}}_{\beta \bk} 
    + \sum_{\alpha \beta} [ \Delta_{\alpha \beta} (\bk) c^\dagger_{\alpha -\bk} c^{{\dagger}}_{\beta \bk} + \text{H.c.}]
    \, ,
\end{equation}
where $h$ is the normal-state Bloch matrix (which we will often take to describe a tight-binding model on a lattice system), $\Delta$ the superconducting order parameter, and $\alpha, \beta = ( \sigma, o)$ are generalised quantum indices incorporating spin $\sigma$ and orbital $o$ degrees of freedom. We keep our presentation general, and $H_0$ represents the \textit{clean} superconducting system, free from impurities.
We then introduce an impurity term $V$, to get the total Hamiltonian:
\begin{equation}
    H = H_0 + V \, .
\end{equation}
For example, a scalar on-site impurity located at the origin could be written down as\,\cite{balatsky2006}:
\begin{equation} \label{eqn:impurity_ham}
    V = \sum_{i\sigma o}  V^{\phantom{\dagger}}_0 \delta^{\phantom{\dagger}}_{i, \, \boldsymbol{R} = 0} c^\dagger_{i \sigma o} c^{\phantom{\dagger}}_{i \sigma o} \, .
\end{equation}
After performing a Bogoliubov transformation, where our Hamiltonians $H, H_0$ and impurity potential $V$ become matrices written in Nambu space, we can write down the Green's functions of the combined/total and clean systems:
\begin{align}
    G^{-1} &= z- H & G_0^{-1} &= z - H_0 \, ,
\end{align}
for complex frequency $z$. Setting $z=i \omega_n$ returns the Matsubara Green's functions, and $z = \omega \pm i \Gamma$, $\Gamma \rightarrow 0^{+}$ give the retarded/advanced Green's functions $G^{R/A}$. 
The Green's function on the (discrete) lattice sites $\bR$ is related by Fourier transform to reciprocal space
\begin{equation}
    G (\bR, \bR') = \frac{1}{N^2} \sum_{\bk \bk'} e^{i (\bk \cdot \bR - \bk' \cdot \bR')} G ( \bk, \bk') \, ,
\end{equation}
and we can exploit the translation invariance of the clean system to write
\begin{equation}
    G_0 (\bR, \bR') = G_0 (\bR - \bR') = \frac{1}{N} \sum_{\bk} e^{i \bk \cdot (\bR - \bR')} G ( \bk) \, .
\end{equation}
For a point impurity let $V$ now denote its Nambu matrix on the defect site.
All repeated visits to this site are included in
$T=[1-VG_0(0,0)]^{-1}V$. The change in the propagator is then
\begin{equation}
 \delta G(\bR,\bR')=G_0(\bR,0)T G_0(0,\bR').
\end{equation}
What does the tip see between lattice sites? For Wannier functions
$w_o$ the electron propagator at the tip contains contributions from
pairs of sites and orbitals,
\begin{equation}
 \delta G_{ee}(\br,\br)=\sum_{\bR o,\bR' o'}
 w_o(\br-\bR)\,\delta G_{ee}^{oo'}(\bR,\bR')\,
 w_{o'}^*(\br-\bR').
\end{equation}
Taking the spin trace with $\sigma_a$ as in Eq.~\eqref{eq:measured}
gives the corresponding charge or spin map. The off-site terms
are retained in the continuum maps of Fig.~\ref{fig:compare}.

\section{Superconducting models of \texorpdfstring{Sr$_2$RuO$_4$}{Sr2RuO4}}

In Fig. \ref{fig:sr} we used a Wannier-90 projected\,\cite{Pizzi_2020}, DFT derived tight-binding model for a monolayer of Sr$_2$RuO$_4$, with lattice constants $a=b=3.81 \AA$ and included 15$\AA$ of vacuum to either side. The DFT calculations were performed in VASP 6.5 \cite{Kresse_VASP_1996,Kresse_VASP_1999} using a k-grid of $7\times7\times1$ and a plane-wave cutoff of 600 eV. We then projected the bands onto the $t_{2g}$ subspace to obtain the three-orbital non-interacting tight binding model for the $d_{xz}$, $d_{yz}$ and $d_{xy}$ orbitals, equivalent to that performed in other works. We then added local spin--orbit coupling via $H^{SOC} = \lambda \vec L \cdot \vec S$, where $\vec L$ and $\vec S$ are the orbital angular momentum and Pauli matrices respectively with 

\begin{equation}
L_x = \begin{pmatrix} 0 & 0 & i \\ 0 & 0 & 0 \\ -i & 0 & 0 \end{pmatrix} \,, \qquad
L_y = \begin{pmatrix} 0 & 0 & 0 \\ 0 & 0 & -i \\ 0 & i & 0 \end{pmatrix} \, , \qquad
L_z = \begin{pmatrix} 0 & -i & 0 \\ i & 0 & 0 \\ 0 & 0 & 0 \end{pmatrix} \, ,
\end{equation}
and the columns and rows are ordered as [$d_{xz}$, $d_{yz}$ and $d_{xy}$] to generate an effective $6\times6$ Hamiltonian with spin indices. We set $\lambda=100$~meV.

To introduce superconductivity we further define the real-space superconducting order parameters for the $B_{1g}$ ($d_{x^2-y^2}$), $B_{2g}$ ($d_{xy}$) and $A_{2g}$ ($g_{xy(x^2-y^2)}$), via the lowest harmonic approximation. Assuming only intra-orbital pairing and equal magnitude of the gap on each orbital, for $B_{1g}$ we have nodes along the diagonals, so the lowest harmonic gives real-space bonds of  $+\Delta$ at $\mathbf{R}=[\pm1,0]$ and $-\Delta$ at $\mathbf{R}=[0,\pm1]$. For $B_{2g}$, we have nodes along the $x$ and $y$ nearest neighbour bonds so the lowest harmonic has $+\Delta$ on $\mathbf{R}=[\pm1,\pm1]$ and $-\Delta$ on $\mathbf{R}=[\mp1,\pm1]$. For $A_{2g}$, the vertical, horizontal and diagonal directions are all nodal, so the lowest non-zero gap occurs on the $R=[\pm2,\pm1]$, $R=[\mp2,\pm1]$ and $R=[\mp1,\pm2]$ bonds. Where $\Delta$ is arranged so that 90 degree rotation preserves $\Delta$, but a mirror symmetry flips it $-\Delta$. We normalise $\Delta$ in each model such that the total gap in the density of states is 5 meV. 

We then simulate the real space continuum local density of states (cLDOS) using calcQPI \cite{calcQPI} assuming Slater-type orbitals with the spherical harmonics of the $d_{xz}$,$d_{yz}$ and $d_{xy}$ orbitals, setting radius equal to 0.5$\AA$ and zheight=1. We use a cutoff window of $\pm 3$ unit cells and calculate the cLDOS using $2048\times2048$ k-points. Input files can be found in the PURE repository.

\section{Generalisation of symmetry arguments}
\label{sec:generalisation}

How do the symmetry arguments carry over to a multiorbital
system with SOC and repeated scattering from the impurity?
We work in a basis of real orbitals. Let $u_g$ act on both
spin and orbital indices. A global gauge phase drops out
of the normal-state Bloch Hamiltonian, so that
\begin{equation}
    h ( g \bk ) = u_g \, h (\bk) \, u_g^{-1} \, ,
\end{equation}
We extend this symmetry to the superconducting system by going to a Nambu basis $\psi_\bk = \left( c^{\phantom{\dagger}}_\bk , i \sigma_y (c^{\dagger}_{-\bk})^T \right)$. The BdG Hamiltonian $H$ then transforms under the symmetry $g$ as
\begin{equation}
    H ( g \bk ) = U_g \, H (\bk) \, U_g^{-1} \, ,
\end{equation}
where the BdG Hamiltonian and $U_g$ are defined as:
\begin{align}
    H &= \begin{pmatrix}
        h & \Delta \\
        \Delta^\dagger & -h
    \end{pmatrix} \, , &
    U_g &= \begin{pmatrix}
        e^{i \varphi_g / 2} \, u_g & 0 \\
        0 & e^{-i \varphi_g / 2} \, u_g
    \end{pmatrix} \, .
    \label{eq:bdg_defn}
\end{align}
Note that the $i \sigma_y$ factor in the Nambu basis definition of the hole sector means that spin rotations and time reversal symmetry act on the holes identically to electrons\,\cite{BalianWerthamer1963}.

Then, the superconducting pairing $\Delta = \Psi + \mathbf{d} \cdot \boldsymbol{\sigma}$ transforms as
\begin{equation}
    \Delta ( g \bk) = e^{i \varphi_g } u^{\phantom{-}}_g \Delta (\bk) \, u_g^{-1} \, ,
\end{equation}
which we label as an $\varepsilon (g) = + 1$ symmetry analogously to Eq.\,\eqref{eq:eps}.

What changes when $g$ requires TR? Write $\Theta=i\sigma_y\mathcal K$, where $\mathcal K$ denotes complex conjugation.
Time-reversal symmetry acts on the electron and hole sectors identically, i.e.
\begin{align}
\Theta \, c^{\phantom{\dagger}}_\bk \, \Theta^{-1} &= i \sigma_y c^{\phantom{\dagger}}_{-\bk} \, & 
\Theta \, i \sigma_y (c^{\dagger}_{-\bk})^T \, \Theta^{-1} &= (i \sigma_y)^2 (c^{\dagger}_{\bk})^T \, ,
\end{align}
reversing the momentum $\bk \rightarrow - \bk$. Therefore, the BdG matrix transforms under a combined point group, gauge transformation and time-reversal symmetry as
\begin{align}
    H ( - g \bk ) &= U_g \, H^* (\bk) \, U_g^{-1} =  U_g \, H^T (\bk) \, U_g^{-1} \, , &
    U_g &= \begin{pmatrix}
        e^{i \varphi_g / 2} \, u_g \, i \sigma_y & 0 \\
        0 & e^{-i \varphi_g / 2} \, u_g \, i \sigma_y
    \end{pmatrix} \, ,
\end{align}
where we exploited the Hermiticity of the Hamiltonian $H^* = H^T$. The superconducting order parameter matrix therefore transforms as
\begin{equation}
    \Delta ( - g \bk) = e^{i \varphi_g } u^{\phantom{-}}_g \sigma_y^{\phantom{-}} \, \Delta^* (\bk) \, \sigma_y^{\phantom{-}} u_g^{-1} \, .
\end{equation}
Noting that fermionic antisymmetry requires that
\begin{equation}
    \Delta(\bk) (i \sigma_y)
    = \hat{\Delta} (\bk)
    =  - \hat{\Delta}^T (-\bk)
    = - (i \sigma_y)^T \Delta^T (-\bk)
    = i \sigma_y \Delta^T (-\bk)
    \Rightarrow \Delta^\dagger (-\bk) = \sigma_y \, \Delta^* (\bk) \, \sigma_y \, ,
\end{equation}
we can rewrite the transformation of the superconducting order parameter matrix as
\begin{equation}
    \Delta ( g \bk) = e^{i \varphi_g } u^{\phantom{-}}_g \, \Delta^\dagger (\bk) \, u_g^{-1} \, ,
    \label{eq:sc_hidden_sym_def}
\end{equation}
which we label as an $\varepsilon (g) = - 1$ symmetry, again analogously to Eq.\,\eqref{eq:eps}.

To summarise, we define the superconducting system as having a `hidden' symmetry if for every $g$ in the point group of the system, the Hamiltonian satisfies:
\begin{equation}
    \varepsilon (g) = 
    \begin{cases}
        +1 \, , & H ( g \bk ) = U_g \, H (\bk) \, U_g^{-1} \, , \\
        -1 \, , & H ( -g \bk ) = U_g \, H^T (\bk) \, U_g^{-1} \, , \\
    \end{cases}
    \label{eq:h_gen_sym}
\end{equation}
where 
\begin{align}
    U_g &= \begin{pmatrix}
        e^{i \varphi_g / 2} \, v  & 0 \\
        0 & e^{-i \varphi_g / 2} \, v
    \end{pmatrix} \, , &
    \varepsilon (g) &=
    \begin{cases}
        +1 \, , & v = u_g \, , \\
        -1 \, , & v =  u_g \, i \sigma_y \, . \\
    \end{cases}
    \label{eq:ug_def}
\end{align}
If $H$ satisfies this hidden symmetry, then so does its Green's function $G$. This is true for the clean system, and provided the non-magnetic defect respects the site symmetry, this is also true for the total Green's function of the system, and the difference in the Green's functions $\delta G = G - G_0$ which we use to define the QPI. Note that as mentioned in the main text, the relevant point group is the point group of the impurity site.

Since the impurities introduce scattering between momenta, the object $V = V (\bk, \bk')$ and the total Green's function $G = G (\bk, \bk')$ now depend on two momenta. Under time reversal symmetry, the two momenta will swap, meaning that the `hidden' symmetries for the Green's function are expressed as
\begin{equation}
    \varepsilon (g) = 
    \begin{cases}
        +1 \, , & G ( g \bk, g\bk' ) = U_g \, G (\bk, \bk') \, U_g^{-1} \, , \\
        -1 \, , & G ( -g \bk', -g\bk ) = U_g \, G^T (\bk, \bk') \, U_g^{-1} \, , \\
    \end{cases}
    \label{eq:g_gen_sym}
\end{equation}
where $U_g$ is the same as Eq.\,\eqref{eq:ug_def}.

To obtain the Fourier transform of the LDOS, it is convenient
to take the spectral discontinuity before summing over $\bk$.
In particular, the Fourier transform of a real spin map need
not itself be real. With $\delta A_e=(\delta G^A_{ee}-\delta G^R_{ee})/(2\pi i)$
we have, for the lattice Fourier convention above,
\begin{equation}
 \delta\rho_a(\bq,\omega)=\frac{1}{N}\sum_{\bk}
 \Tr[\sigma_a\delta A_e(\bk,\bk+\bq;\omega)] .
 \label{eq:delta_rho_k}
\end{equation}
Here the trace is over spin and orbital indices. Both resolvents
obey Eq.~\eqref{eq:g_gen_sym}, as does their difference.
For $\varepsilon(g)=+1$ change variables in the sum for $g\bq$
to $g\bk$. The gauge phases cancel in the electron block and
cyclically permuting the trace replaces $\sigma_a$ by
$u_g^{-1}\sigma_a u_g$. For $a=x,y,z$ this is
$\sum_b(R_g)_{ab}\sigma_b$, where $R_g$ acts on an axial vector.

For $\varepsilon(g)=-1$ use $-g(\bk+\bq)$ instead. The two
momenta now occur in reverse order, precisely as required by
the transpose in Eq.~\eqref{eq:g_gen_sym}. Moving the transpose
onto the spin matrix in the trace gives
\begin{equation}
 [\sigma_y u_g^{-1}\sigma_a u_g\sigma_y]^T
 =-\sum_b(R_g)_{ab}\sigma_b,
\end{equation}
since $\sigma_y\sigma_b\sigma_y=-\sigma_b^T$ for each spin
component. The identity matrix is unchanged in either case. Thus
\begin{align}
 \delta\rho(g\bq)&=\delta\rho(\bq),\nonumber\\
 \delta\boldsymbol\rho_s(g\bq)&=\varepsilon(g)R_g\,\delta\boldsymbol\rho_s(\bq).
 \label{eq:delta_rho_xfm}
\end{align}
This gives Eq.~\eqref{eq:selection} for the full impurity
propagator, irrespective of the scattering strength, provided
the defect and the tunnelling weights respect the stated symmetries.

\section{Minimal triangular model}\label{sec:model}

As a minimal model, we consider a nearest-neighbour tight binding model with Rashba spin--orbit coupling on the triangular lattice\,\cite{Bunney2024}
\begin{equation}
    h  = - t \sum_{\langle i j \rangle \, \sigma } c_{i \sigma}^\dagger c_{j \sigma} \, +\mu \sum_{i \, \sigma } c_{i \sigma}^\dagger c_{i \sigma} - i \alpha \sum_{\langle i j \rangle \, \sigma \sigma'} ( \boldsymbol{\rho}_{ij} \times \boldsymbol\sigma )^z_{\sigma \sigma'} c_{i \sigma}^\dagger c_{j \sigma'} \, ,
\end{equation}
where we set $t = 1, \, \mu = -0.1, \, \alpha = 0.1$.
The vector $\boldsymbol\rho_{ij}$ is the vector pointing from site $i$ to $j$, and the vector $\boldsymbol\sigma = (\sigma_x, \sigma_y, \sigma_z)$ is the vector of Pauli matrices.

Now we consider what the possible `hidden' superconducting pairings might be.
The lattice vectors are $\mathbf{a}_1 = a (1,0), \, \mathbf{a}_2 = a (1/2, \sqrt{3}/2)$ with $\mathbf{a}_3 = \mathbf{a}_2 - \mathbf{a}_1 $. The next nearest neighbour vectors are given by $\mathbf{a}_1' = \mathbf{a}_1 + \mathbf{a}_2$, $\mathbf{a}_2' = \mathbf{a}_2 + \mathbf{a}_3$ and
$\mathbf{a}_3' = \mathbf{a}_3 - \mathbf{a}_1$.
Defining $k_j = \bk \cdot \mathbf{a}_j$ and $k_j' = \bk \cdot \mathbf{a}_j'$, we construct the pairings from the following functions:
\begin{subequations}
\begin{align}
\gamma_{s}(\mathbf k) &= 1 && \\
\gamma_{s'}(\mathbf k) &= \tfrac23\left(\cos k'_1+\cos k'_2+\cos k'_3\right) && \approx 2-\tfrac32k^2a^2 \\
\gamma_{p_x}(\mathbf k) &= \tfrac13\left(2\sin k_1+\sin k_2-\sin k_3\right) && \approx k_xa \\
\gamma_{p_y}(\mathbf k) &= \tfrac{1}{\sqrt3}\left(\sin k_2+\sin k_3\right) && \approx k_ya \\
\gamma_{d_{x^2-y^2}}(\mathbf k) &= 2\cos k_1-\cos k_2-\cos k_3 && \approx -\tfrac34\left(k_x^2-k_y^2\right)a^2 \\
\gamma_{d_{xy}}(\mathbf k) &= \sqrt3\left(\cos k_2-\cos k_3\right) && \approx -\tfrac32k_xk_ya^2 \\
\gamma_{f}(\mathbf k) &= \tfrac23\left(\sin k_1-\sin k_2+\sin k_3\right) && \approx -\tfrac1{12}k_x\left(k_x^2-3k_y^2\right)a^3 \\
\gamma_{f'}(\mathbf k) &= \tfrac23\left(\sin k'_1-\sin k'_2+\sin k'_3\right) && \approx -\tfrac{\sqrt3}{4}k_y\left(3k_x^2-k_y^2\right)a^3
\end{align}
\label{eq:pairing_fns_defn}
\end{subequations}
For each function, we have included its series expansion around the $\Gamma$ point.
We can then construct full superconducting pairings $\Delta = \Psi + \mathbf{d} \cdot \boldsymbol{\sigma}$
\begin{subequations}
\begin{align}
&d+id\;(E_2): && \Psi=\Delta_0\left[\gamma_{d_{x^2-y^2}}+i\gamma_{d_{xy}}\right], && \mathbf{d}=0, \\ 
&s+ip\;(A_1+iA_1): && \Psi=\Delta_0, && \mathbf{d} 
=3i\Delta_0\left(-\gamma_{p_y},\,\gamma_{p_x},\,0\right),  \label{eq:s+ip} \\[10pt] 
&s+is'\;(A_1+iA_1): && \Psi=\Delta_0\left[1+i\gamma_{s'}\right], && \mathbf{d}=0, \\ 
&s+if\;(A_1+iB_2): && \Psi=\Delta_0, && \mathbf{d}=i\Delta_0\gamma_f\,\hat{\mathbf z}, \\ 
&d-id\;(E_2): && \Psi=\Delta_0\left[\gamma_{d_{x^2-y^2}}-i\gamma_{d_{xy}}\right], && \mathbf{d}=0, \\ 
&p+ip\;(E_1): && \Psi=0, && \mathbf{d}=\Delta_0\left[\gamma_{p_x}+i\gamma_{p_y}\right]\hat{\mathbf z}, \\ 
&f+if'\;(B_2+iB_1): && \Psi=0, && \mathbf{d}=\Delta_0\left[\gamma_f+i\gamma_{f'}\right]\hat{\mathbf z}. 
\end{align}
\label{eq:tri_sc_defns}
\end{subequations}
All of these pairings correspond to `hidden' orders. In the following modelling, the amplitude of the pairings $\Delta_0$ is set so that the spectral gap is fixed to $0.1$.

We model QPI using a scalar impurity, with a Lorentzian profile in momentum space. In Nambu space, this is written as
\begin{align}
    V (\mathbf q) = \frac{v_0}{1+|\mathbf q|^2/|\mathbf b_1|^2}\,\tau_z \, ,
\end{align}
where we set the impurity strength $v_0 = 0.1$ and $|\mathbf b_1| =4\pi/(\sqrt3 a)$ is the length of a reciprocal lattice vector. Note that in our modelling $\mathbf{q}$ remains in the first Brillouin zone.
We then obtain the QPI by calculating the continuum local density of states as given in Eq.\,\eqref{eq:measured}. We further employ the Born approximation, fixing bias voltage $\omega = 0.05$ and broadening $\Gamma = 0.002$. The Wannier orbitals were chosen to be $s$-orbitals, with a functional form $w(\mathbf r) = \exp[-\kappa(\sqrt{r^2+z^2}-z)]$ with tip height $z=5$ and $\kappa = 7.23$. All plots are calculated on a 1200$^2$ momentum grid.

\begin{figure}[tbp]
\centering
\includegraphics[width=.85\linewidth]{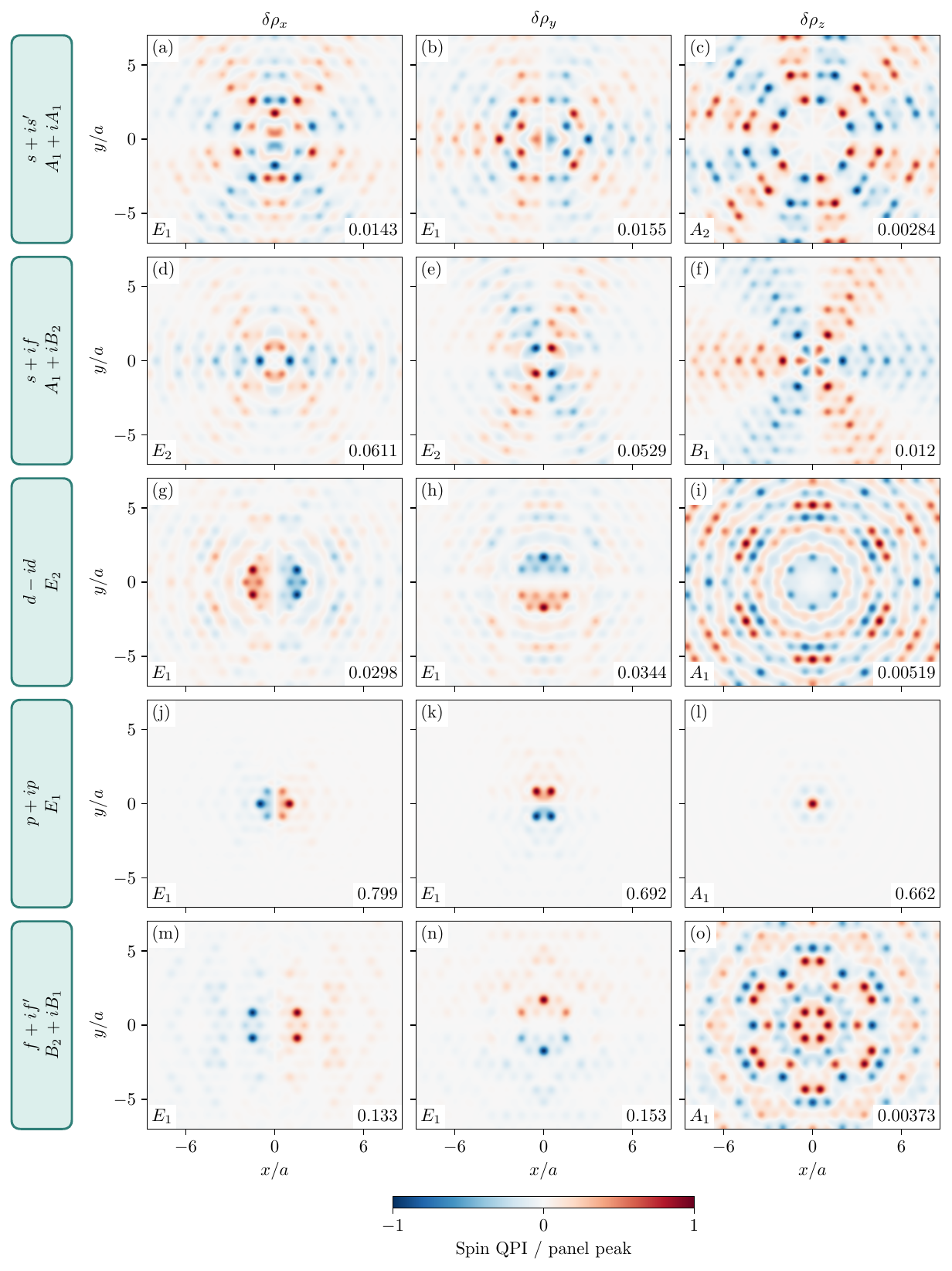}
\caption{
Spin QPI for more `hidden' superconducting pairings on the triangular lattice.
The model contains Rashba spin--orbit coupling, which creates an in-plane spin texture.
Each row shows spin QPI response for a pairing listed in Eq.\,\eqref{eq:tri_sc_defns} (except the first two which appear in Fig.\,\ref{fig:compare}).
By the selection rules (Eq.\,\eqref{eq:selection}), $\delta \rho_z \in \varepsilon \otimes A_2$.
Spin QPI is calculated as the change in the continuum local density of states in the Born approximation, using $s$-wave orbitals centred on lattice sites as the Wannier orbitals.
The irrep of $C_{6v}$ that the spin QPI transforms under is listed in the bottom left of each panel.
Each panel is normalised to its own maxima; the absolute values of the peaks are shown in the bottom right of each panel.
}\label{fig:fullmaps}
\end{figure}

The first two pairings are plotted in Fig.\,\ref{fig:compare}, and 
the other pairings are plotted in Fig.\,\ref{fig:fullmaps}.

\section{Limitations of the node--antinode diagnostic}\label{sec:node}

Suppose that, on reversing the bias, a node in the charge LDOS
at an impurity site becomes an antinode. What does this tell us
about the superconducting state? In Sn/Si(111) this observation
has been proposed as a fingerprint of chiral
pairing~\cite{CaiZhang,PRX}. Here we ask whether a superconductor
which preserves TR can give rise to the same pattern.

\subsection{What does the node tell us about the bound state?}

Consider a bound state of energy $E_b>0$, with electron and hole
amplitudes $u_s(\br)$ and $v_s(\br)$ for spin $s$. Including its
particle--hole partner, the contribution to the charge LDOS is
\begin{equation}
 \rho_b(\br,\omega)=\sum_s\left[
 |u_s(\br)|^2\delta(\omega-E_b)
 +|v_s(\br)|^2\delta(\omega+E_b)\right].
\end{equation}
Thus, if the bound state has only hole weight at the impurity
site, we see a node there at $+E_b$ and an antinode at $-E_b$.
Away from the impurity the same state can have appreciable
electron weight.

How might this come about? For a scalar point impurity the
electron and hole amplitudes on the impurity site are coupled
through the local anomalous Green's function of the clean system,
\begin{equation}
 F_{\rm loc}(\omega)=\frac{1}{N}\sum_{\bk}
 [G_0(\bk,\omega)]_{eh}.
\end{equation}
Suppose, for simplicity, that $F_{\rm loc}$ vanishes within the gap.
Writing $g_e$ and $g_h$ for the local electron and hole blocks
of $G_0$, the $T$-matrix for a potential $U_0\tau_z$ then takes
the particularly simple form
\begin{equation}
 T(\omega)=
 \begin{pmatrix}
 (U_0^{-1}-g_e)^{-1}&0\\
 0&(-U_0^{-1}-g_h)^{-1}
 \end{pmatrix}.
\end{equation}
A pole of the hole block at $+E_b$, with the electron block regular
there, gives precisely the situation described above. Particle--hole
symmetry places the corresponding electron pole at $-E_b$.
At no point have we required the superconductor to break TR.

\subsection{Chiral and helical pairing in Sn/Si(111)}

\begin{figure}[h!]
\centering
\includegraphics[width=.62\linewidth]{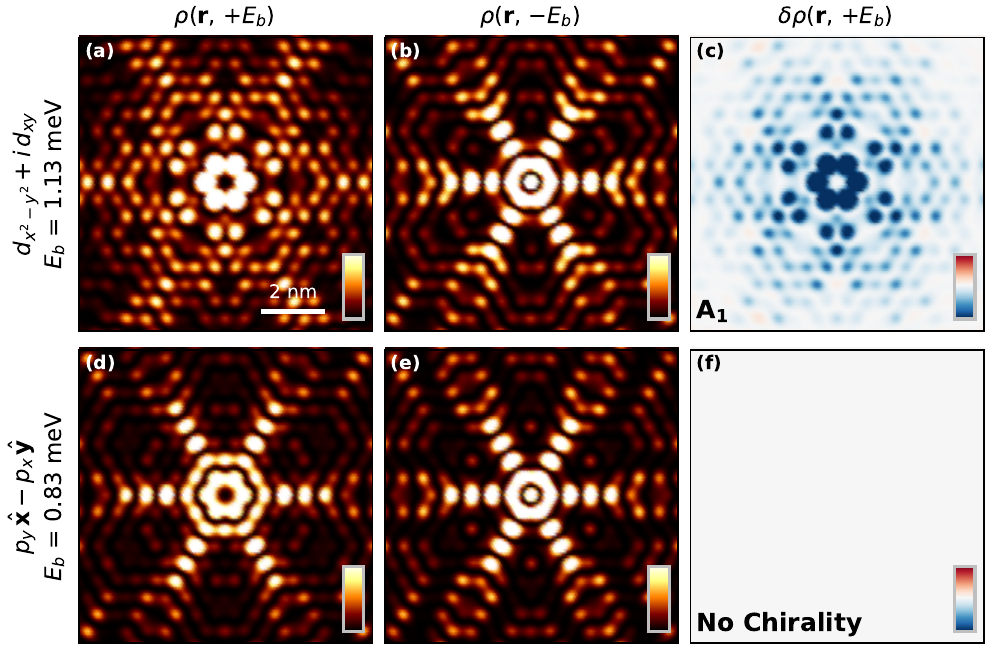}
\caption{Impurity bound states in Sn/Si(111) for (a--c) chiral
$d_{x^2-y^2}+id_{xy}$ pairing ($E_b=1.13$~meV) and
(d--f) helical triplet pairing ($E_b=0.83$~meV).
The first two columns show the continuum charge LDOS at opposite
bound-state biases. The last column shows the difference between
opposite out-of-plane spin projections at $+E_b$. The empty
panel in (f) indicates a vanishing spin signal.}
\label{fig:snsi}\label{fig:snsi_v2}
\end{figure}

To see whether this distinction matters in practice, we consider
two competing pairing symmetries on the triangular lattice of Sn
adatoms~\cite{Wolf2022,Biderang2022,Bunney}. 
We use the normal-state
model of Marchetti \emph{et al.}~\cite{Marchetti} and compare chiral
$d_{x^2-y^2}+id_{xy}$ pairing with a TR-invariant helical triplet.
For the latter we take the helical $p$-wave triplet identical to the triplet part of Eq.\,\eqref{eq:s+ip}.
This choice of $\mathbf d$ follows the nearest-neighbour
Rashba spin texture~\cite{Frigeri2004,Smidman2017}.

Compare first the two charge maps at positive bias in
Fig.~\ref{fig:snsi}(a,d). In both cases the centre of the defect
is dark. On reversing the bias, spectral weight appears at the
centre in both cases [Fig.~\ref{fig:snsi}(b,e)]. Thus, if we were
to identify chiral pairing on the basis of this contrast alone,
we would reach the same conclusion for the helical state.
We stress that in the presence of SOC the odd momentum dependence
of $\mathbf d$ alone does not imply $F_{\rm loc}=0$. The suppression
of the positive-bias weight in the helical state is a result of
the calculation.

Now compare the last column of Fig.~\ref{fig:snsi}. For $d+id$
we find a finite, fully symmetric out-of-plane spin signal.
For the helical state the signal vanishes. Indeed, since both
the helical state and the impurity preserve TR, it must vanish
for \emph{any} tip polarisation and at \emph{every} bias.

\subsection{What if the tip is tilted?}

\begin{figure}[h!]
\centering
\includegraphics[width=.62\linewidth]{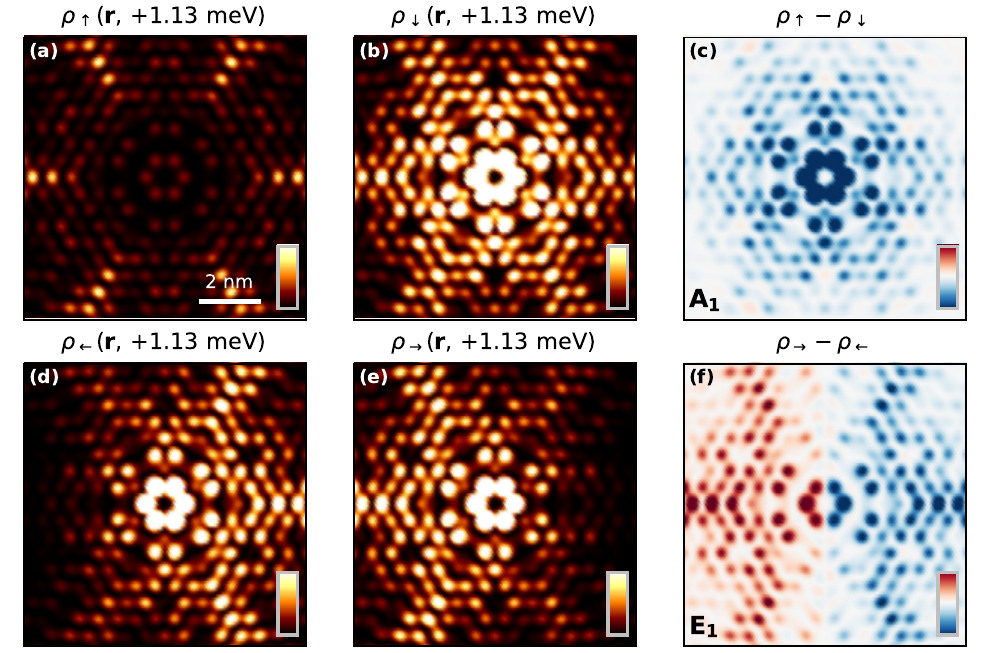}
\caption{Spin-resolved continuum LDOS for $d+id$ pairing in
Sn/Si(111) at $+1.13$~meV. Panels (a,b) show opposite
out-of-plane spin projections and (c) their difference,
$\rho_\uparrow-\rho_\downarrow$. Panels (d,e) show opposite
in-plane projections and (f) the difference
$\rho_\rightarrow-\rho_\leftarrow$. The two spin responses
belong to $A_1$ and $E$, respectively, of $C_{3v}$.}
\label{fig:snsi_tip}
\end{figure}

There is one difference from the triangular-lattice example of
the main text. Although the Sn atoms form a triangular lattice,
the underlying Si substrate reduces the symmetry to
$C_{3v}$~\cite{Marchetti}. A half turn about the defect is no
longer a symmetry, so averaging opposite points need not remove
the in-plane contribution.

The remedy is particularly simple. Compare the two difference
maps in Fig.~\ref{fig:snsi_tip}(c,f). The out-of-plane map is
unchanged by a $120^\circ$ rotation, whereas the in-plane
components transform as a doublet. Even without knowing the tip orientation, we can therefore
isolate the out-of-plane signal by averaging over three rotations,
\begin{equation}
 \frac{1}{3}\sum_{j=0}^{2}\delta\rho_{\mathbf n}(C_3^j\br,\omega)
 =n_z\delta\rho_z(\br,\omega).
\end{equation}

\section{Charge QPI around magnetic impurities}\label{sec:magnetic}

Instead of using a spin-polarised tip, could we use a magnetic
impurity and measure the charge LDOS with an ordinary tip?
Consider, for instance, a $d+id$ superconductor and an impurity
moment pointing along $z$ at a $C_{6v}$ site. The exchange field
$J_z$ of the impurity transforms in precisely the same way as the
out-of-plane spin of the tip. Both are odd under TR and transform
as $A_2$. We might therefore expect the two measurements to give
the same information.

To first order in $J_z$ this is indeed the case as far as symmetry
is concerned. The charge response linear in $J_z$ transforms as
$A_2\otimes\varepsilon$ and is therefore fully symmetric for $d+id$.
The difficulty is that scattering twice from the moment also gives
a fully symmetric contribution, since $A_2\otimes A_2=A_1$.
This contribution is allowed even for a TR-invariant superconductor.
Thus a fully symmetric charge map alone cannot establish broken TR
in the host. For $\varepsilon=A_1$ the situation is more favourable,
since the linear term belongs to $A_2$ and can be separated from
the $A_1$ background by reflection.

Suppose, however, that we can reverse the impurity moment while
keeping the bulk superconducting state fixed. TR relates the
charge maps according to
\begin{equation}
 \delta\rho(\br,\omega;\Delta,J_z)
 =\delta\rho(\br,\omega;\Delta_{\rm TR},-J_z).
\end{equation}
Taking the difference of the two measurements, we obtain
\begin{align}
 \delta\rho_{\rm odd}(\Delta,J_z)
 &=\tfrac12[\delta\rho(\Delta,J_z)-\delta\rho(\Delta,-J_z)]\nonumber\\
 &=\tfrac12[\delta\rho(\Delta,J_z)-\delta\rho(\Delta_{\rm TR},J_z)].
\end{align}
Remarkably, reversing the moment allows us to compare the two
TR partners without having to switch between them. For a
TR-invariant state the difference vanishes to all orders in
the impurity potential, provided the moment is the only TR-odd
external perturbation and the two measurements are otherwise
equivalent.

There is a practical difficulty with this proposal. For
$\varepsilon=A_2$ the impurity moment couples directly to the
local TR-odd bilinear through the symmetry-allowed free-energy term
\begin{equation}
 F_{\rm imp}=-\gamma J_z\operatorname{Im}
 [\eta_1^*(\br_{\rm imp})\eta_2(\br_{\rm imp})],
\end{equation}
where $\gamma$ is a coupling constant. The moment can therefore
favour one chirality locally. If reversing the moment also switches
the superconducting state to its TR partner, the two charge maps
are identical and the signal we seek is lost. This is one reason
to favour a non-magnetic defect and a weakly coupled spin-polarised
tip.

\end{document}